\documentclass[11pt, a4paper]{article}
\usepackage{amsmath,amssymb}
\usepackage{geometry}
\usepackage{cite}
\usepackage{amsthm}
\usepackage{graphicx}
\usepackage{enumitem}

\usepackage{fullpage}
\usepackage{hyperref}

\usepackage{float}
\usepackage{caption}
\usepackage{color}

\newtheorem{theorem}{Theorem}    
\newtheorem{lemma}[theorem]{Lemma}        
\newtheorem{proposition}[theorem]{Proposition}

\newcommand{\compC}{\mathbb{C}}

\newcommand{\bigO}{\mathcal{O}}
\newcommand{\realR}{\mathbb{R}}
\DeclareMathOperator{\Ai}{Ai}

\begin{document}

\title{{Plancherel--Rotach asymptotics of unitary Hermite polynomials and distribution of Lee--Yang zeros of Curie-Weiss model}} 

\author{
  Shuhai Li\thanks{School of Mathematical Sciences, University of Chinese Academy of Sciences, Beijing, P.~R.~China 100049 \newline
  	email: \href{mailto:lishuhai23@mails.ucas.ac.cn}{\protect\nolinkurl{lishuhai23@mails.ucas.ac.cn}}}
  \and
  Tiening Hu\thanks{School of Mathematical Sciences, University of Chinese Academy of Sciences, Beijing, P.~R.~China 100049 \newline
  	email: \href{mailto:lishuhai23@mails.ucas.ac.cn}{\protect\nolinkurl{hutiening24@mails.ucas.ac.cn}}}
  \and
  Dong Wang\thanks{School of Mathematical Sciences, University of Chinese Academy of Sciences, Beijing, P.~R.~China 100049 \newline
    email: \href{mailto:wangdong@wangd-math.xyz}{\protect\nolinkurl{wangdong@wangd-math.xyz}}}
}

\maketitle

\begin{abstract}
  We study the Lee--Yang polynomials arising from the partition function of the Curie--Weiss model throught their relation to the unitary Hermite polynomials $H_n(z; \sigma^2/n)$. Using saddle-point analysis of their integral representations, we develop a unified asymptotic theory for $H_n(z;\sigma^{2}/n)$. We show that the zeros lie on an arc of the unit circle when $\sigma<2$, fill the entire circle when $\sigma>2$, and display an Pearcey-type universal behavior near the critical value $\sigma=2$. These results deepen the Lee--Yang theory for the Curie--Weiss model and provide new analytic tools for the asymptotic analysis of Lee--Yang polynomials.
\end{abstract}


\section{Introduction}

Since the seminal work of Lee and Yang~\cite{Lee-Yang52}, the study of complex zeros of partition functions has become a fundamental tool for understanding phase transitions in statistical mechanics. For the Ising model, the so-called Lee--Yang zeros not only reveal the location of phase transitions in the complex external field plane, but their global distribution also encodes universal macroscopic behavior. Over the past decades, the investigation of such zeros has evolved into an interdisciplinary research area at the intersection of statistical physics, complex analysis, and probability~\cite{Friedli-Velenik17, Fisher65}. From this perspective, both the global and local distributions of the zeros of $Z_n$ carry detailed information about critical phenomena, and have therefore attracted considerable attention in recent years; see, for instance,~\cite{Deger-Flindt20,Deger-Brange-Flindt20}. We refer to \cite{Hou-Jiang-Newman23} for a review of Lee-Yang zeros. In recent years, Lee--Yang zeros have attracted renewed attention in connection with universality, quantum dynamics, and non-Hermitian systems; see, for example, \cite{LeeYangPRL2021, LeeYangQCD2023}.

Among the many models in statistical mechanics, the Curie--Weiss model (or the Ising model on the complete graph) stands out as one of the most classical and analytically tractable mean-field systems~\cite{Friedli-Velenik17, Temperley54, Kac69}. It exhibits a genuine phase transition in magnetization and possesses partition functions with a remarkably rich analytic structure~\cite{Ellis-Newman78, Ellis-Newman78a}. A noteworthy recent development is the discovery by Kabluchko~\cite{Kabluchko22} that the Curie--Weiss partition function can be represented in terms of the unitary Hermite polynomials $H_n(z;\sigma^2/n)$. His results also include explicit descriptions of the limiting global density of the Lee--Yang zeros for positive parameters. Beyond providing a new analytic perspective on the Curie--Weiss model, this representation builds a bridge to finite free probability. In particular, unitary Hermite polynomials play a central role in finite free multiplicative convolution~\cite{Arizmendi23}. For further background on finite free probability, we refer to~\cite{Marcus-Spielman-Srivastava22}. Subsequent works have further explored the distribution of complex zeros and their connections with random analytic functions and asymptotic zero 
distributions; see, for example, \cite{AmeurByun2023}.

Kabluchko’s results describe the limiting global density of the Lee--Yang zeros (or equivalently, of the unitary Hermite polynomials). However, the high-order cumulants of the magnetization
\begin{equation}
    \langle\!\langle M^k\rangle\!\rangle =\partial_h^k\ln Z_n(h).
\end{equation}
 are generically determined by the leading Lee--Yang zeros that are closest to the real axis \cite{Deger-Flindt20,Deger-Brange-Flindt20}. Thus it is important to study the local limits of the leading zeros. In~\cite[Remark 2.6]{Kabluchko22}, Kabluchko comments that for the unitary Hermite polynomials, ``on the circle ${\lvert z\rvert = 1}$ one may expect an asymptotic result of Plancherel--Rotach type; see~\cite[Theorem 8.22.9]{Szego75} for the case of the classical Hermite polynomials.''

In this paper, we study the Plancherel--Rotach type asymptotics of the unitary Hermite polynomials, or equivalently, the local limits of the Lee--Yang zeros. Recall that the Plancherel--Rotach asymptotics of the classical Hermite polynomials feature the Airy limit. For the unitary Hermite polynomials, we derive not only the Airy limit, but also a Pearcey limit, which does not occur for classical orthogonal polynomials. The present work is based on a detailed saddle-point analysis, through which we develop a comprehensive asymptotic framework for $H_n(z;\sigma^2/n)$ in both positive and negative parameter regimes. Our results enrich the Lee--Yang theory for the Curie--Weiss model and provide analytic tools applicable to a broader class of mean-field systems and Lee--Yang-type polynomials. The universal Airy- and Pearcey-type scaling limits identified here also appear in random matrix theory, integrable systems, and critical phenomena; see, for example, \cite{DaiXuZhang2020, ErdosCusp2025}.

\subsection{Description of the model}

\paragraph{Partition function of Curie--Weiss model}

We consider the Ising model defined on a complete graph with vertices $1,\dotsc,n$ and ferromagnetic interactions $J_{ij} \ge 0$ for each pair $i,j \in \{1,\dotsc,n\}$. Let $h \in \realR$ be the external magnetic field. The partition function \cite{Kabluchko22}
\begin{equation}
  Z_n(h) = \sum_{s_1, \dotsc, s_n \in \{ \pm 1 \}} \exp \left( \sum^n_{i = 1} \sum^n_{j = 1} J_{ij} s_i s_j + h \sum^n_{k = 1} s_k \right).
\end{equation}
Let $P_n(z)$ be the degree-$n$ polynomial defined by
\begin{equation}
  Z_n(h) = e^{-nh} P_n(e^{2h}).
\end{equation}
By the Lee--Yang circle theorem~\cite{Lee-Yang52}, all zeros of $P_n(z)$ lie on the unit circle. We remark that the Lee--Yang circle theorem does not apply if $J_{ij} < 0$, that is, the interactions are antiferromagnetic.

When $J_{ij}=K>0$ for all $i,j$, the model reduces to the Curie--Weiss model. This model was introduced as a tractable mean-field approximation for studying phase transitions; see Temperley~\cite{Temperley54} and Kac~\cite{Kac69}. The behavior of the Curie--Weiss model at real parameters $(K,h)$ has been extensively studied by Ellis and Newman~\cite{Ellis-Newman78, Ellis-Newman78a}. For a comprehensive account, we refer to the book of Friedli and Velenik~\cite{Friedli-Velenik17}.

\paragraph{Unitary Hermite polynomials}

Unitary Hermite polynomials $H_n(z; \sigma^2)$ are defined as \cite[Equation (1.5)]{Kabluchko22}
\begin{equation}
  H_n(z; \sigma^2) = \sum^n_{j = 0} (-1)^{n - j} \binom{n}{j} \exp \left( -\frac{\sigma^2 j(n - j)}{2} \right) z^j.
\end{equation}
They occur in the study of finite free probability, where the unitary Hermite polynomials $H_n(z;\sigma^2/(n-1))$ play the role of the normal distribution for finite free additive convolution. For further background on finite free probability, we refer to~\cite{Marcus-Spielman-Srivastava22}.

The connection between the Curie--Weiss model and unitary Hermite polynomials was established in~\cite[Equation (1.9)]{Kabluchko22} as (with inverse temperature $\beta=2n K$)
\begin{equation}
\begin{aligned}
    Z_n(h) & = \sum^n_{j = 0} \binom{n}{j} e^{K(2j - n)^2 + h(2j - n)} 
             = (-1)^n e^{n^2K - nh} H_n(-e^{2h}; 8K).
\end{aligned}
\end{equation}
By the Lee--Yang circle theorem, the zeros of $H_n(z; \sigma^2)$ are on the unit circle. In this paper we consider the Plancherel--Rotach type asymptotics of $H_n(z; \sigma^2)$, which is equivalent to the local limiting distribution of zeros of $Z_n(h)$. Our work is based on the integral representation of the unitary Hermite polynomials~\cite[Equation (3.7)]{Kabluchko22}
\begin{equation} \label{eq:int_formula_Kabluchko}
  H_n(z; \frac{\sigma^2}{n}) = (-1)^n \frac{\sqrt{n}}{\sqrt{2\pi \sigma^2}} \int^{\infty}_{-\infty} (1 - z e^t)^n e^{-\frac{n}{2} (\frac{t}{\sigma} + \frac{\sigma}{2})^2} dt,
\end{equation}
and our tool is the saddle point analysis.

\subsection{Main results}

We state the Plancherel--Rotach type asymptotics of $H_n(z; \sigma^2/n)$, and consider $z$ on the unit circle. The asymptotic behaviour of $H_n(z; \sigma^2/n)$ away from the unit circle is already determined by the logarithmic asymptotics established by Kabluchko~\cite{Kabluchko22}. In particular, for $|z|\neq 1$ the leading exponential growth rate follows from his results. Therefore, it suffices here to focus on $|z|=1$.

Since $H_n(z; \sigma^2/n)$ is a real analytic function with real coefficients, it satisfies the symmetry $H_n(\overline z; \sigma^2/n) = \overline{H_n(z; \sigma^2/n)}$. Consequently, it is sufficient to restrict our attention to the case $\{z = -e^{i\theta} : \theta \in [0, \pi] \}$. To state the results for $H_n(z; \sigma^2/n)$, we need to set up some notation.

\begin{lemma} \label{lem:saddle_point}
  \begin{enumerate}
  \item  \label{en:lem:saddle_point:1}
  Suppose $\sigma^2 > 0$. We consider the equation
  \begin{equation} \label{eq:saddle_point_im_part}
    \Im \left( \frac{4}{\sigma^2} u - \tan(u) \right) = 0, \quad \Im u > 0, \quad \Re u \in [0, \frac{\pi}{2}].
  \end{equation}
  The solutions of \eqref{eq:saddle_point_im_part} are of the form
  \begin{equation} \label{eq:x(y)_in_u}
    u = x(y) + iy,
  \end{equation}
  where the domain of $y$ is the interval $[a(\sigma), b(\sigma)]$ if $\sigma^2 > 4$, and is the interval $(0, b(\sigma)]$ if $\sigma^2 \in (0, 4]$, such that $a(\sigma)$ and $b(\sigma)$ are determined by the equations
\begin{align} \label{eq:a(sigma)_b(sigma)}
  \tanh(a(\sigma)) = {}& \frac{4}{\sigma^2} a(\sigma), \quad \sigma^2 > 4, & \coth(b(\sigma)) = {}& \frac{4}{\sigma^2} b(\sigma), \quad \sigma^2 > 0,
\end{align}
  and for $y$ in the interval $[a(\sigma), b(\sigma)]$ or $(0, b(\sigma)]$, $x(y)$ is determined uniquely by the equation
\begin{equation} \label{eq:imaginary_xy}
  	\cos(2x)=\frac{\sigma^2\sinh(2y)}{4y}-\cosh(2y).
\end{equation}
\item  \label{en:lem:saddle_point:2}
  If $\sigma^2 > 4$, as $y$ runs over $[a(\sigma), b(\sigma)]$, $x(y)$ increases from $0$ to $\pi/2$, and $\Re (\frac{4 u}{\sigma^2} - \tan(u))$ increases from $0$ to $2\pi/\sigma^2$. If $\sigma^2 \in (0, 4]$, as $y$ runs over $(0, b(\sigma)]$, $x(y)$ increases from $x^*(\sigma)$ to $\pi/2$, and $\Re (\frac{4u}{\sigma^2} - \tan(u))$ increases from $2\theta^*(\sigma)/\sigma^2$ to $2\pi/\sigma^2$, such that $\lim_{y \to 0^+} x(y) = x^*(\sigma)$ and $\lim_{y \to 0^+} \Re (\frac{4u}{\sigma^2} - \tan(u)) = 2\theta^*(\sigma)/\sigma^2$, where
  \begin{align} \label{eq:theta^*(sigma)}
    x^*(\sigma) = {}& \arccos(\frac{\sigma}{2}), & \theta^*(\sigma) = {}& 2\arccos \frac{\sigma}{2} - \sigma\sqrt{1 - \frac{\sigma^2}{4}}.
  \end{align}
  \end{enumerate}
\end{lemma}

\begin{lemma}\label{real_saddle_points_when_sigma^2<4}
  Suppose $\sigma^2 < 4$. We consider the equation
  \begin{equation} \label{reduced_saddle_point_real}
    \frac{4}{\sigma^2} u - \tan(u) = \frac{2\theta}{\sigma^2}, \quad u \in [0, \frac{\pi}{2}).
  \end{equation}
\begin{enumerate}
    \item If $\theta\in(\theta^*(\sigma),\pi]$, then \eqref{reduced_saddle_point_real} has no solution.
    \item If $\theta=\theta^*(\sigma)$, then \eqref{reduced_saddle_point_real} has the unique solution $u=x^*(\sigma)$ in $\left[0,\frac{\pi}{2}\right)$.
    \item If $\theta\in\left[0,\theta^*(\sigma)\right)$, then \eqref{reduced_saddle_point_real} has two solutions $u_1,u_2\in\left[0,\frac{\pi}{2}\right)$ with $u_1<x^*(\sigma)<u_2$, and $u_1 = 0$ if $\theta = 0$. Moreover, function $4/\sigma^2 - \sec^2 u$ is positive at $u_1$ and negative at $u_2$.
\end{enumerate}
\end{lemma}

\begin{theorem} \label{thm:main}
	Let $\sigma>0$ be fixed and consider the unitary Hermite polynomial $H_n(-e^{i\theta};\sigma^2/n)$, $\theta\in[0,\pi]$.
	Let
	\begin{equation} \label{eq:defn_Psi}
		\Psi(s;\theta)
		=\frac{s^{2}}{2}
		+ \log \cos \left(\frac{\sigma s+\theta}{2}\right),
	\end{equation}
	be the associated phase function.
	The Plancherel--Rotach asymptotics of $H_{n}$, together with the behavior of its
	zeros on the unit circle, naturally separate into the following three regimes.
	
        \begin{enumerate}
        \item \label{enu:thm:main_1}
          ($\sigma^2>4$ case)
          
          For every $\theta\in[0,\pi]$, there exists a unique 
          $u=x(y)+iy\in\compC_{+}$ satisfying \eqref{eq:saddle_point_im_part} such that
	\begin{equation} \label{eq:theta_from_x_and_y}
          \theta = 2x -
          \frac{\sigma^{2}}{2}\,
          \frac{\sin(2x)}{\cosh(2y)+\cos(2x)}.
    \end{equation}
    Then we denote the saddle point
    \begin{equation} \label{eq:defn_s_0(theta)}
      s_0 = s_0(\theta) = \frac{2}{\sigma} u - \frac{\theta}{\sigma}.
      \end{equation}
      As $n\to\infty$,
	\begin{equation} \label{eq:HN-sinusoidal}
		H_n(-e^{i\theta};\sigma^2/n)
		=
		A(\theta)\,n^{-1/2}
		\cos\bigl(n\Phi(\theta)+\phi(\theta)\bigr)
		+\mathcal O(n^{-1}),
	\end{equation}
	where
	\begin{equation} \label{eq:auxillary_functions_saddle_pt}
          \begin{aligned}
            \Phi(\theta)= {}& \Im\Psi\bigl(s_0;\theta\bigr), \quad 
                                                                     A(\theta)= 
                                                                                    2(-1)^n(2e^{i\theta/2})^n e^{-\sigma^2 n/8}\,
                                                                                    \frac{e^{\,n\Re\Psi(s_0;\theta)}}{\sqrt{2\pi\,|\Psi''(s_0;\theta)|}}, \\
            \phi(\theta)= {}& \arg \bigl((-\Psi''(s_0;\theta))^{-1/2}\bigr) \in (0, \pi).
          \end{aligned}
	\end{equation}
	The error term is uniform for $\theta\in[0,\pi]$.

        Thus, as $n\to\infty$, the zeros of $H_n(z;\sigma^2/n)$ become dense on the entire unit circle.
	
      \item \label{enu:thm:main_2}
        ($\sigma^2 < 4$ case)
	
        The limiting behaviour of $H_n(-e^{i\theta}; \sigma^2/n)$ depends on whether $\theta \in [0, \pi]$ is greater or less than $\theta^*(\sigma)$.
        \begin{enumerate}
        \item \label{enu:thm:main_2:1}
	(Bulk region $\theta \in (\theta^*(\sigma), \pi]$)
	In this region, like in the $\sigma^2 > 4$ case, there exists a unique $u = x(y) + iy \in \compC_+$ satisfying \eqref{eq:saddle_point_im_part} such that $\theta$ and $u$ are related by \eqref{eq:theta_from_x_and_y}. We also denote $s_0(\theta)$ by \eqref{eq:defn_s_0(theta)}. The limit of $H_n(-e^{i\theta}; \sigma^2/n)$ is given by \eqref{eq:HN-sinusoidal} and \eqref{eq:auxillary_functions_saddle_pt}.
	
      \item \label{enu:thm:main_2:2}
	(Void region $\theta \in [0, \theta^*(\sigma))$)
	In this region, 
	\begin{equation} \label{eq:H_forbidden}
          \begin{split}
		H_n\left( -e^{i\theta};\frac{\sigma^2}{n}\right)
		= {}&
		\frac{(-1)^n}{\sqrt{|\Psi''(s_1(\theta))|}}\,
		e^{\,n\Lambda(\theta)}\bigl(1+\mathcal O(n^{-1})\bigr), \\
                \Lambda(\theta)= {}& \Psi\bigl(s_1(\theta)\bigr)-\sigma^2/8
		+\log\!\bigl(2e^{i\theta/2}\bigr)\in\mathbb{R}.
          \end{split}
	\end{equation}
	where, with $u_1$ defined in Lemma \ref{real_saddle_points_when_sigma^2<4},
        \begin{equation} \label{eq:defn_s_1}
          s_1(\theta) = \frac{2}{\sigma} u_1 - \frac{\theta}{\sigma}.
        \end{equation}
	
      \item \label{enu:thm:main_2:3}
        (Transition region $\theta=\theta^*(\sigma)+\mathcal O(n^{-2/3})$)
        At the critical value $\theta=\theta^{*}(\sigma)$, the saddle points of $\Psi(\cdot;\theta)$ coalesce into a single degenerate saddle point
        \begin{equation} \label{eq:defn_s^*}
          s^* = \frac{2}{\sigma} x^*(\sigma) - \frac{\theta}{\sigma}.
        \end{equation}
        Introducing the scaling 
	\begin{equation} \label{eq:Airy_scaling}
          \theta = \theta^{*}(\sigma) - \sigma c^{-1} n^{-2/3} \alpha, \quad c=(-\Psi^{(3)}(s^*;\theta^*(\sigma))/2)^{-1/3} = (1 - \frac{\sigma^2}{4})^{-\frac{1}{6}}.
	\end{equation}
	the unitary Hermite polynomials admit the Airy-type asymptotics
	\begin{multline} \label{eq:HN-airy} 
		H_n(-e^{i\theta}; \frac{\sigma^2}{n}) = (-2)^n c \sqrt{2\pi} n^{1/6}  e^{-\frac{\sigma^2}{8} n} e^{\frac{c^{-1}}{2} \alpha (\sqrt{4-\sigma^2}-i\sigma) n^{1/3}} e^{\frac{i\theta^*(\sigma)}{2} n }  
		e^{n\Psi(s^*;\theta^*(\sigma))} \\
                \times \left( \Ai(\alpha)+ \mathcal{O}(n^{-\frac{1}{3}})\right),
	\end{multline}
	where $\Ai(\alpha)$ denotes the Airy function
	\cite[equation (9.5.4)]{Boisvert-Clark-Lozier-Olver10}. 	
        \end{enumerate}

        Thus, as $n \to \infty$, the zeros of $H_n(z; \sigma^2/n)$ become dense on the arc $\{ e^{i\theta}: \theta^*(\sigma) - \pi < \theta < \pi - \theta^*(\sigma) \}$ of the unit circle, and no zeros appear in the arc $\{ -e^{i\theta} : -\theta^*(\sigma) < \theta < \theta^*(\sigma) \}$ of the unit circle.
      \item  \label{enu:thm:main_3}
        ($\sigma^2 = 4 + \bigO(n^{-1/2})$ double scaling case)
	
        \begin{enumerate}
        \item \label{enu:thm:main_3:1}
	(Outer region $\theta \in (0, \pi]$)
	In this region, like in the $\sigma^2 > 4$ case and the outer region of the $\sigma^2 < 4$ case, there exists a unique $u = x(y) + iy \in \compC_+$ satisfying \eqref{eq:saddle_point_im_part} such that $\theta$ and $u$ are related by \eqref{eq:theta_from_x_and_y}. We also denote $s_0(\theta)$ by \eqref{eq:defn_s_0(theta)}. The limit of $H_n(-e^{i\theta}; \sigma^2/n)$ is given by \eqref{eq:HN-sinusoidal} and \eqref{eq:auxillary_functions_saddle_pt}.
      \item \label{enu:thm:main_3:2}
	(Critical region $\theta = \bigO(n^{-1/2})$)
        Under the critical scaling 
	\begin{align} \label{eq:sigma_theta_scaling_Pearcey}
          \sigma = {}& 2 + 2^{-1} \cdot 3^{-\frac{1}{2}} n^{-1/2} \beta, & \theta = {}& 2 \cdot 3^{-\frac{1}{4}} n^{-3/4} \alpha,
	\end{align}
	the integral representation reduces to the Pearcey--type limit 
	\begin{equation}
          H_n \left(-e^{i\theta}; \frac{\sigma^2}{n}\right) = (-1)^n e^{-\frac{\sigma^2}{8} n^2} (2e^{\frac{i\theta}{2}})^n \frac{3^{1/4}}{\sqrt{2\pi}} n^{\frac{1}{4}} (P(\alpha, \beta) + \bigO(n^{-\frac{1}{4}})), 
	\end{equation} 
        where $P(\alpha, \beta)$ is the quartic integral
        \begin{equation} \label{eq:quartic_Pearcey}
         P(\alpha, \beta) = \int_{-i\infty}^{i\infty} \exp\Big[ -\big( \frac{s^4}{4} + \frac{\beta s^2}{2} + \alpha s \big) \Big] ds = \sqrt{2} e^{-3\pi i/8} \mathcal{P}(e^{-3\pi i/4} \beta, \sqrt{2} e^{7\pi i/8} \alpha),
        \end{equation}
	with Pearcey function~\cite[equation (36.2.14)]
	{Boisvert-Clark-Lozier-Olver10} $\mathcal{P}(x,y)  = \int_{-\infty}^{\infty} \exp\Big[ i\big( s^4 + x s^2 + y s \big) \Big] \, ds$.
        \end{enumerate}
	Thus, as $n \to \infty$, the zeros of $H_n(z;\sigma^{2}/n)$ become dense on the entire unit circle and the density vanishes at $-1$.
        \end{enumerate}
\end{theorem}

The distribution of zeros of $H_n(z; \sigma^2/n)$ is illustrated in \cite[Figure 2.1]{Kabluchko22}.

\subsection{Strategy of the proof}

The proof of Theorem~\ref{thm:main} relies on a saddle--point analysis of an
integral representation of the unitary Hermite polynomials.
The large--$n$ asymptotic behavior of $H_n$ is governed by the number, location,
and possible coalescence of the saddle points of the phase function
$\Psi(s;\theta)$.
Different saddle--point configurations lead to oscillatory, exponential, or
critical transitional asymptotics.
\begin{itemize}
	\item 
	In the $\sigma^2 > 4$ case, the two saddle points applied are $s_0(\theta) = \sigma^{-1}(2u - \theta)$ where $u = x(y) + iy$ is define in \eqref{eq:theta_from_x_and_y}, and its complex conjugate $\overline{s_0(\theta)}$. These two saddle points serve as the global maximizers of $\Re\Psi$ along an appropriate steepest--descent contour. This leads to the sinusoidal asymptotic behaviour shown in \eqref{eq:HN-sinusoidal}.
	\item
	In the $\sigma^2 < 4$ case, the same saddle point structure applies in the outer region $\{ |\theta|>\theta^*(\sigma) \}$, that is, the saddle--point equation admits two simple complex--conjugate saddle points $s_0(\theta)$ and $\overline{s_0(\theta)}$. Consequently, the asymptotic behavior of $H_n$ retains the same sinusoidal asymptotic behavior form as in $\sigma^2 > 4$ case. In the transition region $\{ |\theta|=\theta^*(\sigma)+O(n^{-2/3}) \}$, the two complex saddles coalesce into a higher--order saddle point.  After the standard cubic rescaling, one obtains the Airy--type approximation \eqref{eq:HN-airy}. In the void region $\{|\theta|<\theta^*(\sigma)\}$, the complex saddle points disappear and the merged critical point persists as a unique real saddle point $s=s_1(\theta)$, which dominates the asymptotics. Its contribution is purely exponential and produces no oscillatory behavior. Consequently, $H_n$ has no zeros on this interval, giving rise to a spectral gap.
	\item
	In the $\sigma^2 = 4$ case, for $\theta\neq 0$, the saddle--point equation possesses two complex--conjugate simple saddle points like in the $\sigma^2 > 4$ case, and the similar sinusoidal asymptotic behavior as in $\sigma^{2}>4$ remains valid. At $\theta=0$ (i.e.\ $z=-1$), however, these two saddle points, and another one corresponding to $s_1(\theta)$ in the void region in the $\sigma^2 < 4$ case, coalesce into a fourth--order saddle point.
\end{itemize}

\section{Proof of Theorem \ref{thm:main}}
\label{section: Positive parameter}

Inspired by the contour integral representation of the classical Hermite
polynomials, we rewrite \eqref{eq:int_formula_Kabluchko} in a form suitable
for the application of the steepest--descent method.
With the substitution $s=-it/\sigma$ and $z= -e^{i\theta}$,
$\theta\in(-\pi,\pi)$, we obtain
\begin{equation} \label{eq:simplified_Kabluchko}
  \begin{aligned}
    H_n(-e^{i\theta}; \frac{\sigma^2}{n}) &=  (-1)^n \frac{\sqrt{n}}{\sqrt{2\pi} i} e^{-\frac{\sigma^2}{8} n} 
                                           \int^{i\infty}_{-i\infty} e^{\frac{n}{2} s^2} 
                                           \left( e^{-\frac{i\sigma}{2} s} - e^{i\theta} e^{\frac{i\sigma}{2} s} \right)^n ds \\[0.3em]
                                         &=  (-1)^n \frac{\sqrt{n}}{\sqrt{2\pi} i} e^{-\frac{\sigma^2}{8} n} 
                                           (2 e^{\frac{i\theta}{2}})^n 
                                           \int^{i\infty}_{-i\infty}  e^{n\Psi(s;\theta)} ds,
  \end{aligned}
\end{equation}
where $\Psi(s;\theta)$ is defined in \eqref{eq:defn_Psi}. The integrand in \eqref{eq:simplified_Kabluchko} is of the standard form to apply the steepest descent method.
Consequently, the large-$n$ behaviour of $H_n$ is determined by the saddle points of the phase
function $\Psi(s;\theta)$.

For generic values of $\theta$, the saddle points of $\Psi$ are simple,
and the uniform steepest--descent expansion applies along suitable contours on which
$\Im\Psi$ is constant and $\Re\Psi$ attains its maximum only at the relevant saddle point(s).
The existence and construction of such contours are provided in
Section~\ref{app:steepest}.
For later reference, and to fix notation, we state the following classical result. 

\begin{proposition}
	\label{prop:simple-saddle}
	Let
	\begin{equation}
		I_n(z)=\int_{\mathcal C(z)} e^{n\Phi(s;z)} g(s;z)\, ds,
	\end{equation}
	where $\mathcal C(z)$ is a steepest contour such that $\Im \Phi(s; z)$ is constant with respect of $s$, and it is through a saddle point
	$s_0(z)$ of $\Phi(\cdot;z)$. We assume that $\mathcal{C}(z)$ is described by the parametric equation $s=s(t; z), t\in (a,b)\subset\mathbb{R}$ and $s_0(z) =s(t_0; z)$ with $s'_0(t_0; z) \neq 0$.
	Assume that $\Phi(s;z)$ and $g(s;z)$ are analytic in $s$ in a neighborhood of
	$s_0(z)$ and continuous in $z$ for $z$ ranging in a compact set $K$.
	Suppose that $\Phi'(s_0(z);z)=0$, $|\Phi''(s_0(z);z)|\ge c>0$, uniformly for $z\in K$, and that $\Re\Psi(s;z)$  attains its unique maximum on $\mathcal C(z)$ at $s_0(z)$, namely  $\Phi''(s_0(z);z)(s'(t_0))^2<0$.
        Suppose the steepest descent directions at $s_0(z)$ are $\varphi_0(z)$ and $\varphi_0(z) + \pi$ such that $\varphi_0(z)$ and $\varphi_0(z) + \pi$ are the arguments of the two values of $(-\Phi''(s_0(z);z))^{-1/2}$, and furthermore suppose that $\varphi_0(z)$ is the direction of $\mathcal{C}(z)$ at $s_0(z)$, that is, $\varphi_0=\arg(s'(t_0))$.

	Then, for every $m\in\mathbb N$, as $n\to\infty$,
	\begin{equation}
		\label{eq:simple-saddle-expansion}
		I_n(z)
		= e^{n\Phi(s_0(z);z)} e^{i\varphi_0(z)}
		\sqrt{\frac{2\pi}{n\lvert \Phi''(s_0(z);z) \rvert}}
		\left(
		g(s_0(z);z)
		+ \sum_{k=1}^{m-1}\frac{a_k(z)}{n^k}
		+ R_{m,n}(z)
		\right),
	\end{equation}
	where the remainder satisfies $|R_{m,n}(z)|\le C_{K,m}\,n^{-m}$, uniformly for $z\in K$.
	The coefficients $a_k(z)$ are explicitly determined by the Taylor expansions of
	$\Phi$ and $g$ at $s_0(z)$.
      \end{proposition}
 Before giving the proof of this proposition, we remark that throughout our paper, steepest contours are equivalent to constant--phase contours, that is, contours along which $\Im \Phi(s)$ is constant; see \cite{Bleistein-Handelsman86,Olver97}.      
\begin{proof}[Sketch of proof of Proposition \ref{prop:simple-saddle}]
	The result is a standard consequence of the steepest--descent method.
	Under the stated assumptions, the contour $\mathcal C(z)$ passes through the
	simple saddle point $s_0(z)$ in a direction along which
	$\Re(\Phi(s;z))$ attains a strict local maximum which is also the unique global maximum.
	Consequently, the main contribution to the integral comes from a small
	neighborhood of $s_0(z)$, while the contribution from the remainder of the
	contour is exponentially small as $n\to\infty$, uniformly for $z\in K$.
	
	Expanding the phase function to the second order at $s_0(z)$ and the amplitude
	to the zeroth order reduces the local contribution to a Gaussian integral.
	The steepest--descent direction uniquely fixes the phase of
	$\Phi''(s_0(z);z)$ and hence the branch of the square root appearing in the
	leading term.
	Higher--order terms in the expansions of $\Phi$ and $g$ generate the
	asymptotic series in inverse powers of $n$, and the stated remainder estimate
	follows from the Gaussian decay together with the uniform non--degeneracy
	condition $|\Phi''(s_0(z);z)|\ge c>0$.
\end{proof}

The saddle points are given by the critical points of the phase function $\Psi(s;\theta)$,
that is, by the solutions of
\begin{equation} \label{eq:saddle_point}
	\frac{d}{ds}\Psi(s;\theta)
	= s - \frac{\sigma}{2} \tan \left( \frac{1}{2}(\sigma s + \theta) \right) = 0.
\end{equation}
Below we look for the solutions of \eqref{eq:saddle_point}. Since  equation \eqref{eq:saddle_point} is symmetric under complex conjugation, we only need to consider its solutions on the upper half plane or the real line.

To make the structure of the saddle point equation more transparent,
we introduce the change of variables $u=\frac{\sigma s+\theta}{2}$.
In terms of $u$, equation \eqref{eq:saddle_point} reduces to
\begin{equation} \label{reduced_saddle_point}
	\frac{4}{\sigma^2} u - \tan(u) = \frac{2\theta}{\sigma^2}.
\end{equation}

We first apply the saddle point method to \eqref{eq:simplified_Kabluchko} and prove Parts \ref{enu:thm:main_1}, \ref{enu:thm:main_2:1} and \ref{enu:thm:main_2:3} of Theorem \ref{thm:main}. The proof of Parts \ref{enu:thm:main_2:2} and \ref{enu:thm:main_3:2} of Theorem \ref{thm:main} involves higher order saddle points and will be explained later.

\subsection{Solution of \eqref{reduced_saddle_point} and the proof of Lemmas \ref{lem:saddle_point} and \ref{real_saddle_points_when_sigma^2<4}}
\label{sec:2.1}

In this section we find solutions of \eqref{reduced_saddle_point} for any $\sigma^2 > 0$ and $\theta \in \realR$. Due to the periodicity and symmetry of $\tan(u)$, we only need to look for the solution of \eqref{reduced_saddle_point} in the region $\{ u \in \compC : \Im u > 0,\ 0 \leq \Re u \leq \pi/2 \}$. Because, first, if $u = u_0$ solves \eqref{reduced_saddle_point}, then $\overline{u_0}$ also does, so we do not need to consider the lower half plane; second, if $u = u_0$ solves \eqref{reduced_saddle_point} with parameter $\theta$, then $u = -u_0$ solves \eqref{reduced_saddle_point} with parameter $-\theta$, so we do not need to consider the second and the third quadrants; third, if $u = u_0$ solves \eqref{reduced_saddle_point} with parameter $\theta$, then $u = u_0 + k\pi$ \eqref{reduced_saddle_point} with parameter $\theta + k\pi$, so we only need to consider $\{ \Re u \in [-\pi, \pi] \}$.

\subsubsection{Solution of \eqref{reduced_saddle_point} in the region $\{ u \in \compC : \Im u > 0,\ 0 \leq \Re u \leq \pi/2 \}$ and the proof of Lemma \ref{lem:saddle_point}}\label{sec:2.1.1}

We first analyze the existence of complex saddle points, and write $u=x+iy$ and first consider the region $y>0$. Using the identity
\begin{equation} \label{eq:tan(x+iy)}
	\tan(x+iy)
	= \frac{\sin(2x)+i\sinh(2y)}{\cos(2x)+\cosh(2y)},
\end{equation}
equation \eqref{reduced_saddle_point} can be written in real and imaginary parts as
\begin{subequations}\label{eq:saddle_point_real_imaginary_parts}
	\begin{align}
		\Re \left(\frac{4}{\sigma^2} u - \tan(u)\right) = \dfrac{4x}{\sigma^2} -\dfrac{\sin(2x)}{\cos(2x)+\cosh(2y)}= {}& \frac{2\theta}{\sigma^2}, \label{eq:saddle_point_real_imaginary_parts_real} \\
		\Im \left(\frac{4}{\sigma^2} u - \tan(u)\right) = \dfrac{4y}{\sigma^2} -\dfrac{\sinh(2y)}{\cos(2x)+\cosh(2y)}= {}& 0. \label{eq:saddle_point_real_imaginary_parts_imaginary}
	\end{align}
\end{subequations}

\paragraph{Solution of \eqref{eq:saddle_point_real_imaginary_parts_imaginary}}


  A straightforward computation shows that, for fixed $y>0$ and varying $x \in [0, \pi/2]$, the left-hand side of \eqref{eq:saddle_point_real_imaginary_parts_imaginary}
  the imaginary part of $\frac{4}{\sigma^{2}}\,u - \tan(u)$ is a strictly increasing function of $\cos(2x)$.  
  Its minimum is attained at $\cos(2x)=-1$ and equals $\frac{4}{\sigma^{2}}y - \frac{e^{y}+e^{-y}}{e^{y}-e^{-y}},$ while its maximum is attained at $\cos(2x)=1$ and equals $\frac{4}{\sigma^{2}}y - \frac{e^{y}-e^{-y}}{e^{y}+e^{-y}}.$
  

Consequently, \eqref{eq:saddle_point_real_imaginary_parts_imaginary} admits a solution with $\Im u=y>0$
if and only if the quantity $(4/\sigma^{2})y$ lies between the two extremal values identified above, that is,
\begin{equation} \label{eq:ineqalities_in_y+}
  \tanh(y) \leq \frac{4}{\sigma^2} y \leq \coth(y).
\end{equation}
Moreover, we have that \eqref{eq:ineqalities_in_y+} holds if and only if
\begin{align}
  y \in {}& [a(\sigma), b(\sigma)], \quad \sigma^2 > 4, & y \in {}& (0, b(\sigma)], \quad \sigma^2 \leq 4,
\end{align}
where $a(\sigma)$ and $b(\sigma)$ are the unique positive solutions of
\begin{equation}
	\tanh a(\sigma) = \frac{4a(\sigma)}{\sigma^{2}},
	\qquad
	\coth b(\sigma) = \frac{4b(\sigma)}{\sigma^{2}}.
\end{equation}

We let $x$ be the function in $y$ as defined in \eqref{eq:x(y)_in_u}. Then \eqref{eq:saddle_point_real_imaginary_parts_imaginary} implies that
\begin{equation}\label{eq:2nd_line_saddle_point_real_imaginary_parts}
  \cos(2x)=\frac{\sigma^2\sinh(2y)}{4y}-\cosh(2y).
\end{equation}
Then since
\begin{equation}
  \begin{split}
    & \frac{d}{dy} \left( \frac{\sigma^2\sinh(2y)}{4y}-\cosh(2y) \right) \\
    = {}& \frac{\sigma^2}{2y}\cosh(2y)
      -\frac{\sigma^2}{4y^2}\sinh(2y)
      -2\sinh(2y) \\
    = {}& \frac{\sigma^2}{2y}\left(2\sinh^2(y)+1\right)
         -\frac{\sigma^2}{4y^2}\sinh(2y)
         -4\sinh(y)\cosh(y) \\
    \leq {}& 4\coth(y)\sinh^2(y)
            +\frac{\sigma^2}{2y}
            -\frac{\sigma^2}{4y^2}\sinh(2y)
            -4\sinh(y)\cosh(y) \\
    = {}& \frac{\sigma^2}{4y^2}\left(2y-\sinh(2y)\right)
         <0,
  \end{split}
\end{equation}
$\cos(2x)$ is a decreasing function of $y$. If we take $x \in [0, \pi/2]$, then $x$ is an increasing function of $y$. Now we have finished the proof of Part \ref{en:lem:saddle_point:1} of Lemma \ref{lem:saddle_point}, and the range of $x(y)$. 

\paragraph{Solution of \eqref{eq:saddle_point_real_imaginary_parts_real} based on \eqref{eq:saddle_point_real_imaginary_parts_imaginary}}

When we consider equation \eqref{eq:saddle_point_real_imaginary_parts_real}, we assume that $u = x(y) + iy$ in \eqref{eq:x(y)_in_u} is the solution of \eqref{eq:saddle_point_real_imaginary_parts_imaginary} and regard the left-hand side of \eqref{eq:saddle_point_real_imaginary_parts_real} as a function of $y$. Then if $\sigma^2$ is taken as a constant, \eqref{eq:saddle_point_real_imaginary_parts_real} expresses $\theta$ as a function of $y$, and 
\begin{equation}
  \begin{split}
    \frac{2}{\sigma^2} \frac{d \theta}{dy} = {}& \frac{d}{dy} \left( \dfrac{4x}{\sigma^2} -\dfrac{\sin(2x)}{\cos(2x)+\cosh(2y)} \right) \\
    = {}& \frac{4}{\sigma^2} \frac{dx}{dy} - 2\dfrac{1+\cos(2x)\cosh(2y)}{(\cos(2x)+\cosh(2y))^2} \frac{dx}{dy}
          + 2 \dfrac{\sin(2x)\sinh(2y)}{(\cos(2x)+\cosh(2y))^2},\\
  \end{split}
\end{equation}
On the other hand, by taking derivative with respect to $y$ on both sides of \eqref{eq:2nd_line_saddle_point_real_imaginary_parts}, we have
\begin{equation}
  \dfrac{2}{\sigma^2}
  -\dfrac{1+\cos(2x)\cosh(2y)}{(\cos(2x)+\cosh(2y))^2}= 
  \dfrac{\sin(2x)\sinh(2y)}{(\cos(2x)+\cosh(2y))^2} \frac{dx}{dy}
\end{equation}
which implies that
\begin{equation}\label{eq:dtheta/dy}
  \frac{2}{\sigma^2} \frac{d \theta}{dy} = 2 \frac{\sin(2x)\sinh(2y)}{(\cos(2x)+\cosh(2y))^2} \left( \left( \frac{dx}{dy} \right)^2 + 1 \right) > 0,
\end{equation}
and then $\theta$ is an increasing function of $y$.

For all $\sigma^2 > 0$, we have that when $y = b(\sigma)$, $\theta = \pi$. For $\sigma^2 > 4$, we have that when $y = a(\sigma)$, $\theta = 0$, and for $\sigma^2 \leq 4$, we have that when $y \to 0^+$, $\theta \to \theta^*(\sigma)$, where $\theta^*(\sigma)$ is given in \eqref{eq:theta^*(sigma)} if $\sigma^2 < 4$, and we take $\theta^*(\sigma) = 0$ if $\sigma^2 = 4$. Now we finish the proof of Lemma \ref{lem:saddle_point}.

Summarizing the result obtained above, we have the following result:
\begin{lemma} \label{lem:uniqueness}
  Suppose $\sigma^2 > 4$ and $\theta \in [0, \pi]$, or $0 < \sigma^2 \leq 4$ and $\theta \in (\theta^*(\sigma), \pi]$, the saddle point equation \eqref{eq:saddle_point} has a unique solution in the region $\{ u \in \compC : \Im u > 0 \}$ and the saddle point has the expression $s_0(\theta)$ in \eqref{eq:defn_s_0(theta)}, where $u$ satisfies \eqref{eq:saddle_point_im_part}. For $0 < \sigma^2 \leq 4$ and $\theta \in [0, \theta^*(\sigma)]$, \eqref{eq:saddle_point_real_imaginary_parts} does not have a solution in $\{ u \in \compC : \Im u > 0 \}$.
\end{lemma}
 
\subsubsection{Solution of \eqref{reduced_saddle_point} on $[0, \pi/2)$ with $\sigma^2 < 4$ and the proof of Lemma \ref{real_saddle_points_when_sigma^2<4}}

We now analyze the existence and structure of real solutions of
\eqref{reduced_saddle_point}. We assume that $\sigma^2 < 4$, and only consider it on the interval $[0, \pi/2)$.
The function $\frac{4}{\sigma^2}u-\tan u$ is smooth on this interval.
Moreover, for every $\sigma^2>0$,
\begin{align}
 \left. \frac{4}{\sigma^2}u-\tan u \right\rvert_{u = 0} = {}& 0, & \lim_{u\to \frac{\pi}{2}^-}\frac{4}{\sigma^2}u-\tan u = {}& -\infty.
\end{align}
A direct computation gives
\begin{equation}\label{df(u)}
  \frac{d}{du} \Bigl(\frac{4}{\sigma^2}u-\tan u \Bigr)=\frac{4}{\sigma^2}-\sec^2 u.
\end{equation}

Hence, as $u$ runs over $[0, \pi/2)$, the function $\frac{4}{\sigma^2}u-\tan u$ first increases, and reaches its maximum $\theta^*(\sigma)$ at $\arccos(\sigma/2)$, and then decreases to $-\infty$, where $\theta^*(\sigma)$ is defined in \eqref{eq:theta^*(sigma)}. Hence, we prove Lemma \ref{real_saddle_points_when_sigma^2<4}.

\subsection{Proof of Theorem \ref{thm:main}}

\subsubsection{Proof of Parts \ref{enu:thm:main_1}, \ref{enu:thm:main_2:1} and \ref{enu:thm:main_2:1}}

We have shown that for all $\theta \in [0, \pi]$, the saddle point equation \eqref{eq:saddle_point} has one solution $s_0 = s_0(\theta) \in \compC_+$ is given in \eqref{eq:defn_s_0(theta)}, and then $\overline{s_0} \in \compC_-$ is also a saddle point.

To apply the saddle--point method to the integral representation
\eqref{eq:simplified_Kabluchko}, we deform the original contour (the imaginary
axis) to a steepest--descent contour $\Sigma = \Sigma_1 \cup \Sigma_2$ passing through the conjugate
saddle points $s_0$ and $\overline{s_0}$, where $\Sigma_1$ is from the real axis to $i\infty$ through $s_0$, and $\Sigma_2$ is from $-i\infty$ to the real axis through $\overline{s}_0$. We take $\Sigma_2 = \overline{S_1}$, and by the symmetry of the integrand, we only need to consider the integral over $\Sigma_1$.

The contour $\Sigma_1$ is chosen so that $\Re\Psi(s;\theta)$ attains its global
maximum precisely at $s_0$, and satisfies that $\Im\Psi(s)=\Im\Psi(s_0)$ is constant on $\Sigma_1$. The precise construction of $\Sigma_1$ is given in Lemmas \ref{Steepest_descent_contour_when_theta=pi}, \ref{Steepest_descent_contour_when_theta=0} and \ref{Steepest_descent_contour_single_saddle_point_0<theta<pi} in Section \ref{app:steepest}. Here we only remark that its end point on the real axis is $s = 0$ if $\theta = 0$ and is $s=(\pi-\theta)/\sigma$ if $\theta \in (0, \pi]$.

Therefore, $\Sigma_1$ is a steepest--descent contour,
and $\Re\Psi$ attains its maximum on $\Sigma_1$ uniquely at $s_0$.
By symmetry, $\Sigma_2$ is a steepest--descent contour as well,
and $\Re\Psi$ attains its maximum on $\Sigma_2$ uniquely at $\bar s_0$.
Since $\Psi''(s_0)\neq0$ and $\Psi''(\bar s_0)\neq0$,
both $s_0$ and $\bar s_0$ are simple saddle points.


Having identified the relevant saddle points and constructed the appropriate
steepest contour, we may now apply
Proposition~\ref{prop:simple-saddle}
to expand the integral in \eqref{eq:simplified_Kabluchko} over $\Sigma_1$.
The leading contribution from the neighborhood of $s_0$ is $e^{\,n\Psi(s_0;\theta)}
\sqrt{\frac{2\pi}{n\Psi''(s_0;\theta)}}$, 
with an analogous contribution from the conjugate saddle point $\bar s_0$.
Since the two contributions are complex conjugates,
their sum is twice the real part.
After restoring the global prefactor,
this yields the sinusoidal asymptotic behaviour
stated in \eqref{eq:HN-sinusoidal}.
This completes the proof of Theorem~\ref{thm:main}
in these cases.

\subsubsection{Proof of part \ref{enu:thm:main_2:2}}

For $\theta \in [0, \theta^{*}(\sigma))$, by Lemma \ref{real_saddle_points_when_sigma^2<4},
\begin{align}
  \Psi'(s_{1}(\theta);\theta)= {}& 0, &	\Psi''(s_{1}(\theta);\theta) > {}& 0.
\end{align}
Let $\Sigma_1$ be the steepest curve that starts from $s_1(\theta)$ to $i\infty$ that is constructed in Lemma \ref{Steepest_descent_contour_when_the_two_complex_saddles_coalesce} in Section \ref{app:steepest}, then $\Sigma_2 = \overline{\Sigma_1}$ is also a steepest curve that connects $-i\infty$ and $s_1(\theta)$. We then let $\Sigma = \Sigma_1 \cup \Sigma_2$. We have that $s_{1}(\theta)$ is the global maximizer of $\Re\Psi(\cdot;\theta)$ along $\Sigma$, and $\Im \Psi(s) = 0$ along $\Sigma$.

Expanding the phase function in a neighbourhood of $s_1(\theta)$ yields
\begin{equation}
	\Psi(s;\theta)
	=
	\Psi\bigl(s_1(\theta);\theta\bigr)
	+\frac12\Psi''\bigl(s_1(\theta);\theta\bigr)(s-s_1(\theta))^2
	+\mathcal{O}\!\bigl((s-s_1(\theta))^3\bigr).
\end{equation}
A standard Laplace analysis then gives
\begin{equation}
	\int_{\Sigma} e^{n\Psi(s;\theta)} ds
	=
	i e^{n\Psi(s_1(\theta);\theta)}
	\sqrt{\frac{2\pi}{n\,|\Psi''(s_1(\theta);\theta)|}}
	\left(1+O(n^{-1})\right),
	\qquad n\to\infty.
\end{equation}
Substituting this estimate into the representation \eqref{eq:simplified_Kabluchko}, we obtain \eqref{eq:H_forbidden}.

\subsubsection{Proof of part \ref{enu:thm:main_2:3}}

At the critical angles $\theta=\theta^{*}(\sigma)$, we have that the saddle point $s^{*}$ defined in \eqref{eq:defn_s^*} satisfies
\begin{equation}
	\Psi'(s^{*};\theta^{*})=\Psi''(s^{*};\theta^{*})=0,
	\qquad 
	\Psi^{(3)}(s^{*};\theta^{*}) = \left( \frac{\sigma}{2} \right)^3 \frac{\sin(x^*(\sigma))}{\cos^3(x^*(\sigma))} = -\sqrt{4 - \sigma^2} < 0,
\end{equation}
where $x^*(\sigma) = \arccos(\sigma/2)$ is defined in \eqref{eq:theta^*(sigma)}. To capture the local behavior near this coalescence, we introduce the scaling
\begin{align}
  s = s^{*}+c n^{-1/3}t,
\end{align}
where $c$ is defined in \eqref{eq:Airy_scaling}, and the scaling of $\theta$ as in \eqref{eq:Airy_scaling}.
Under this scaling, a cubic expansion of the phase function yields
\begin{equation}
	n\bigl(\Psi(s;\theta)-\Psi(s^{*};\theta^{*})\bigr)
	=
	-\frac{t^{3}}{3}+\alpha t + \frac{c^{-1}}{2}\sqrt{4-\sigma^2}\alpha n^{1/3}+\mathcal{O}(n^{-1/3}),
\end{equation}
uniformly for bounded $t$. We take the steepest contour $\Sigma=\Sigma_1\cup\overline{\Sigma_1}$ where the construction of $\Sigma_1$ is given in Lemma \ref{Steepest_descent_contour_when_the_two_complex_saddles_coalesce} for $\theta=\theta^*(\sigma)$. Substituting this expansion into the integral representation \eqref{eq:simplified_Kabluchko}, we obtain
\begin{equation}
	H_n\!\left(e^{i\theta};\frac{\sigma^2}{n}\right)
	=
	(-2)^n
	\frac{c n^{1/6}}{\sqrt{2\pi}i}\,
	e^{-\frac{\sigma^2}{8}n}
	e^{\frac{c^{-1}}{2}\alpha(\sqrt{4-\sigma^2}-i\sigma) n^{1/3}}
	e^{\frac{i\theta^*}{2}n}
	e^{n\Psi(s^{*};\theta^*)}
	\bigl(A(\alpha)+\mathcal{O}(n^{-1/3})\bigr),
\end{equation}
where
\begin{equation}
	A(\alpha)
	=
	\int_{-i\infty}^{i\infty}
	\exp\!\left(-\frac{t^3}{3}+\alpha t\right)\,dt
	=
	2\pi i\,\Ai(\alpha).
\end{equation}
This shows that the transition near $\theta=\pm\theta^*(\sigma)$
is governed by the universal Airy function.

\subsubsection{Proof of part \ref{enu:thm:main_3:2}}

At the critical value $\sigma^2=4$, the saddle--point structure is of order $4$ and it gives rise to a new universal scaling regime governed by the Pearcey function.

We consider the double--scaling limit for $\sigma$ and $\theta$ as in \eqref{eq:sigma_theta_scaling_Pearcey}, and let
\begin{equation}
  s = 3^{\frac{1}{4}} n^{-\frac{1}{4}} t,
\end{equation}
where $c$, $\alpha$ and $t$ remain bounded as $n\to\infty$. Under this scaling, a Taylor expansion of the phase function yields
\begin{equation} \label{eq:Pearcey_expansion}
	-n\left( \frac{s^2}{2} + \log\cos\!\left(\frac{\sigma s+\theta}{2}\right) \right) = \frac{t^4}{4} + \frac{\beta}{2}t^2 + \alpha t + \bigO(n^{-\frac{1}{4}}),
      \end{equation}
uniformly for bounded $t$.
We take the steepest contour $\Sigma_1$ as the part of $\{ \Re s = 0\}$ in $\compC_+$, and $\Sigma_2 = \overline{\Sigma_1}$, then the steepest contour $\Sigma = \Sigma_1 \cup \Sigma_2$ is the imaginary axis. Consequently, the integral representation \eqref{eq:simplified_Kabluchko} gives
\begin{equation}
	H_n \left(e^{i\theta}; \frac{\sigma^2}{n}\right) = (-1)^n e^{-\frac{\sigma^2}{8} n^2} (2e^{\frac{i\theta}{2}})^n \frac{3^{1/4}}{\sqrt{2\pi}} n^{\frac{1}{4}} (P(\alpha, \beta) + \bigO(n^{-\frac{1}{4}})), 
\end{equation} 
where $P(\alpha, \beta)$ is the quartic integral defined in \eqref{eq:quartic_Pearcey}.

 
\section{Construction of the steepest descent contours}
\label{app:steepest}

In this section we justify the contour deformations used in the saddle point analysis of \eqref{eq:int_formula_Kabluchko} by constructing suitable steepest descent contours. In this section, we assume that $\sigma > 0$, and for convenience, we use the variable
\begin{equation}
  u=\frac{\sigma s+\theta}{2}, \quad u=x+iy.
\end{equation}
In the section, we work in the $u$--plane, or equivalently the $(x,y)$--plane, and analyze the real and imaginary parts of the phase function $\Psi$.

From \eqref{eq:defn_Psi} we obtain
\begin{equation}\label{eq:Re_Im_of_Psi_xy}
  \begin{cases}
    \Re \Psi(s)=\dfrac{(2x-\theta)^2}{2\sigma^2}-\dfrac{2y^2}{\sigma^2}
    +\dfrac{1}{2}\log\dfrac{\cos(2x)+\cosh(2y)}{2},\\[0.4em]
    \Im\Psi(s)=\dfrac{2y(2x-\theta)}{\sigma^2}
    -\dfrac{1}{2}\arccos\dfrac{1+\cos(2x)\cosh(2y)}
    {\cos(2x)+\cosh(2y)}
  \end{cases}
\end{equation}
for all $x\in(0,\pi/2),y>0$.

By \cite[Section 4.10]{Bleistein-Handelsman86} and \cite[Section 6.6]{Olver97}, a steepest contour is defined as a contour whose tangent is parallel to $\nabla{\left|e^{n\Psi(s)}\right|}=\nabla{e^{n\Re\Psi(s)}}$, which is parallel to $\nabla{\Re\Psi}$. That is, a steepest contour is one on which the magnitude of $e^{n\Psi(s)}$ changes most rapidly with $s$. In the region where $\Psi'(s)\neq 0$, steepest contours are equivalent to constant--phase contours, that is, contours along which $\Im \Psi(s)$ is constant. Since $\Psi(s)$ is real symmetric, we only construct the steepest contour for $s \in \compC_+$, or equivalently, $u \in \compC_+$.

\begin{lemma}[Case $\theta=\pi$]\label{Steepest_descent_contour_when_theta=pi}
  For any $\sigma^2>0$ and $\theta=\pi$, the contour $\Sigma_1=\{\Re u = \pi/2 \}$ in the $u$-upper plane, or equivalently, $\Sigma_1=\{\Re s = 0 \}$ in the $s$-upper plane, is a steepest contour. On $\Sigma_1$, the maximum of $\Re\Psi$ is only achieved at $u=\frac{\pi}{2} + ib(\sigma)$ where $b(\sigma)$ is defined in \eqref{eq:a(sigma)_b(sigma)}, or equivalently $s = \frac{i}{\sigma} b(\sigma)$.
\end{lemma}

\begin{proof}
  On the straight line $x=\pi/2$, $\Im\Psi\equiv-\pi/2$ and $\Re\Psi(s)=-\frac{2y^2}{\sigma^2}+\log\sinh(y)$. Hence
  \begin{equation}
    \frac{\partial(\Re\Psi)}{\partial y}(x,y)=-\frac{4y}{\sigma^2}+\coth(y)
  \end{equation}
  is positive when $0<y<b(\sigma)$, and negative when $y>b(\sigma)$. So $\Re\Psi$ achieves the maximum on $\Sigma_1=\{x=\pi/2,y\geq0\}$ only at $y= b(\sigma)$.
\end{proof}

\begin{lemma}[Case $\theta=0$]\label{Steepest_descent_contour_when_theta=0}
  For $\sigma^2>0$ and $\theta=0$, the contour $\Sigma_1=\{ \Re u = 0 \}$ in the $u$-upper plane, or equivalently, $\Sigma_1=\{ \Re s = 0 \}$ in the $s$-upper plane, is a steepest contour. When $\sigma^2>4$, the maximum of $\Re\Psi$ is only achieved at $u= i a(\sigma)$ where $a(\sigma)$ is defined in \eqref{eq:a(sigma)_b(sigma)}, or equivalently $s = \frac{i}{\sigma} a(\sigma)$; when $0<\sigma^2\leq 4$, the maximum of $\Re\Psi$ is only achieved at the end point $u=0$ in the $u$-upper plane, or $s = 0$ in the $s$-upper plane.
\end{lemma}
\begin{proof}
  On the straight line $x=0$, $\Im\Psi\equiv0$ and $\Re\Psi(s)=-\frac{2y^2}{\sigma^2}+\log\cosh(y)$. Hence
  \begin{equation}\label{partial_y_RePsi_theta=0}
    \frac{\partial(\Re\Psi)}{\partial y}(x,y)=-\frac{4y}{\sigma^2}+\tanh(y).
  \end{equation}
  If $\sigma^2>4$, then $\frac{\partial(\Re\Psi)}{\partial y}(s)>0$ when $0<y<a(\sigma)$, and $\frac{\partial(\Re\Psi)}{\partial y}(s)<0$ when $y>b(\sigma)$, and thus $\Re\Psi$ achieves the maximum on $\Sigma_1=\{x=0,y\geq0\}$ only at $y= a(\sigma)$. If $\sigma^2<4$, then $\frac{\partial(\Re\Psi)}{\partial y}(s)<0$ when $y>0$ , and thus $\Re\Psi$ achieves the maximum on $\Sigma_1=\{x=0,y\geq0\}$ only at the end point $y=0$.
\end{proof}

By Lemma \ref{lem:uniqueness}, we have that if $\sigma^2 > 4$ and $\theta \in (0, \pi)$, or $\sigma^2 \leq 4$ and $\theta \in (\theta^*(\sigma), \pi)$, the saddle point equation \eqref{eq:saddle_point} has only one solution in the upper half plane that is denoted by $s_0 = s_0(\theta)$ in \eqref{eq:defn_s_0(theta)}. Below we denote
\begin{equation}
  u_0=\frac{\sigma s_0+\theta}{2}=x_0+iy_0.
\end{equation}
By Section \ref{sec:2.1.1}, we have that $\Re u_0 \in (0, \frac{\pi}{2})$, or equivalently, $\Re s_0 \in (-\frac{\theta}{\sigma}, \frac{\pi - \theta}{\sigma})$.

\begin{lemma}[Generic complex saddle point case]\label{Steepest_descent_contour_single_saddle_point_0<theta<pi}
  Suppose $\sigma^2 > 4$ and $\theta \in (0, \pi)$, or $\sigma^2 \leq 4$ and $\theta \in (\theta^*(\sigma), \pi)$. There exists a steepest contour $\Sigma_1$ in the $u$-upper plane that passes through $u_0$ and connects $u=\frac{\pi}{2}$ and $u=\frac{\theta}{2}+i\infty$.
\end{lemma}
\begin{proof}
  In order to find the steepest contour passing through $u_0$, we need to study the constant phase contour $\Im\Psi(s)=\Im\Psi(s_0)$. Using the Cauchy--Riemann equations, we have 
  \begin{subequations}\label{eq:real_imaginary_parts_of_Psi}
    \begin{align}
      \dfrac{\partial\Im\Psi}{\partial x}(x,y)={}&-\dfrac{\partial\Re\Psi}{\partial y}(x,y)=
                                                   \dfrac{4y}{\sigma^2} -\dfrac{\sinh(2y)}{\cos(2x)+\cosh(2y)} \label{eq:real_imaginary_parts_of_Psi_a},\\
      \dfrac{\partial\Im\Psi}{\partial y}(x,y)={}&\dfrac{\partial\Re\Psi}{\partial x}(x,y)=\dfrac{4x-2\theta}{\sigma^2} -\dfrac{\sin(2x)}{\cos(2x)+\cosh(2y)}.\label{eq:real_imaginary_parts_of_Psi_b}
    \end{align}
  \end{subequations}
  
  Notice that $\frac{\partial\Im\Psi}{\partial x}(x,y_0)<0$ for $x\in(x_0,\pi/2)$ and $\frac{\partial\Im\Psi}{\partial x}(x,y_0)>0$ for $x\in(0,x_0)$. Also, we have $\frac{\partial\Im\Psi}{\partial y}(x_0,y)<0$ for $y\in(0,y_0)$ and $\frac{\partial\Im\Psi}{\partial y}(x_0,y)>0$ for $y\in(y_0,\infty)$. Consequently, $\Im\Psi(x,y_0)<\Im\Psi(x_0,y_0)$ for $x\in(0,\pi/2)\setminus\{x_0\}$ and $\Im\Psi(x_0,y)>\Im\Psi(x_0,y_0)$ for $y\in(0,\infty)\setminus\{y_0\}$. Thus we may choose $x_1\in(\theta/2,x_0),y_1\in(y_0,\infty),x_2\in(x_0,\pi/2),y_2\in(0,y_0)$ such that  $\Im\Psi(x_1,y_1)=\Im\Psi(x_2,y_2)=\Im\Psi(x_0,y_0)$.
  
  We consider a dynamical system $(x(t),y(t))$ defined by
\begin{equation}\label{dynamical_system_through_x1y1}
    \begin{cases}
        x'=-\dfrac{\partial\Im\Psi(x,y)/\partial y}{\partial\Im\Psi(x,y)/\partial x},\\
        y'=1,
    \end{cases}\quad\text{and} \quad(x(0),y(0))=(x_1,y_1).
\end{equation}
Suppose the maximal time interval is $t\in(\alpha_1,\beta_1)$. Obviously the solution $(x(t),y(t))$ satisfies $\Im\Psi(x,y)=\Im\Psi(x_1,y_1)=\Im\Psi(x_0,y_0)$ and $y(t)=t+y_1$. Since $\frac{\partial\Im\Psi}{\partial y}(\theta/2,y)<0$ for $y>y_0$, we have $\Im\Psi(\theta/2,y)<\Im\Psi(\theta/2,y_0)<\Im\Psi(x_0,y_0)$ for $y>y_0$. So $\Im\Psi(x,y)\neq \Im\Psi(x_0,y_0)$ for all $(x,y)\in \partial([\theta/2,x_0]\times[y_0,\infty))\setminus\{(x_0,y_0)\}$. Since $\frac{\partial\Im\Psi}{\partial x}(x,y)>0$ for $x\in(\theta/2,x_0)$ and $y>y_0$, the solution of \eqref{dynamical_system_through_x1y1} can be extended to arbitrarily large $y$, and correspondingly $\beta_1=\infty$. As $t
\to\infty$, in order to keep $\Im\Psi(x,y)=\Im\Psi(x_0,y_0)$, we have $x\to \frac{\theta}{2}$. As $t$ runs backwards, the solution of \eqref{dynamical_system_through_x1y1} can be extended as long as $y>y_0$, correspondingly $y_0-y_1<t<0$. Therefore $\alpha_1=y_0-y_1$ and $(x(t),y(t))\to (x_0,y_0)$ as $t\to (\alpha_1)^+$.

Now we consider another dynamical system $(x(t),y(t))$ defined by
\begin{equation}\label{dynamical_system_through_x2y2}
    \begin{cases}
        x'=-\dfrac{\partial\Im\Psi(x,y)/\partial y}{\partial\Im\Psi(x,y)/\partial x},\\
        y'=1,
    \end{cases}\quad\text{and} \quad(x(0),y(0))=(x_2,y_2).
\end{equation}
Suppose the maximal time interval is $t\in(\alpha_2,\beta_2)$. We also have $\Im\Psi(x,y)=\Im\Psi(x_2,y_2)=\Im\Psi(x_0,y_0)$ and $y(t)=t+y_2$. Since $\frac{\partial\Im\Psi}{\partial y}(\pi/2,y)>0$ for $y>y_0$, we have $\Im\Psi(\pi/2,y)<\Im\Psi(\pi/2,y_0)<\Im\Psi(x_0,y_0)$ for $0<y<y_0$. Moreover, $\Im\Psi(x,0)=0=\Im\Psi(x_0,0)>\Im\Psi(x_0,y_0)$ for $x_0<x<\pi/2$. So $\Im\Psi(x,y)\neq\Im\Psi(x_0,y_0)$ for all $(x.y)\in\partial([x_0,\pi/2]\times[0,y_0])\setminus\{(x_0,y_0),(\pi/2,0)\}$. As long as $(x,y)$ is in the interior of the rectangle $[x_0,\pi/2]\times[0,y_0]$, the solution of \eqref{dynamical_system_through_x2y2} can be extended. Thus, the maximal interval $(\alpha_2,\beta_2)=(-y_2,y_0-y_2)$. Also,  $(x(t),y(t))\to (x_0,y_0)$ as $t\to(y_0-y_2)^-$ and $(x(t),y(t))\to (\pi/2,0)$ as $t\to(-y_2)^+$.

Take the union of the solution of the previous two dynamical systems, and regard it as a contour $\Sigma_1$ from $(x_0,y_0)$ to $(\theta/2,\infty)$ and $(\pi/2,0)$. When $(x,y)\to(\theta/2,\infty)$ or $(x,y)\to (\pi/2,0)$, $\Re(x,y)\to-\infty$. Moreover, $(x_0,y_0)$ is the only saddle point of $\Psi$ on $\Sigma_1$, and hence $\Re \Psi(s)$ takes its unique maximum on $\Sigma_1$ at $s_0$.
\end{proof}

Next, we apply the same idea to find the steepest curve connecting to a real saddle point. If $\sigma^2 < 4$ and $\theta \in (0, \theta^*(\sigma)]$, recall that $\Psi(u)$ has a real saddle point $u_1$ in Lemma \ref{real_saddle_points_when_sigma^2<4}, and it is related to $s_1(\theta)$ in \eqref{eq:defn_s_1}.

\begin{lemma}[Real saddle point case]\label{Steepest_descent_contour_when_the_two_complex_saddles_coalesce}
  Suppose $\sigma^2<4$ and $\theta \in (0, \theta^*(\sigma)]$. There exists a steepest descent contour $\Sigma_1$ which starts from the real saddle point $u_1$ (The definition of $u_1$ is given in Proposition \ref{real_saddle_points_when_sigma^2<4} , and $x^*(\sigma)$ in \eqref{eq:theta^*(sigma)} is denoted by $x_1$ here by default if $\theta=\theta^*(\sigma)$.) and extends towards $u=\frac{\theta}{2}+i\infty$, and the maximum of $\Re\Psi$ is only attained at $u_1$. 
\end{lemma}
\begin{proof}
  By \eqref{eq:real_imaginary_parts_of_Psi_b}, we have $\frac{\partial\Im\Psi}{\partial y}\left(\frac{\theta}{2},y\right)<0$ and $\frac{\partial\Im\Psi}{\partial y}\left(u_1, y\right)>0$ for all $y>0$. We also notice that $\Im\Psi(x,0)=0$ for all $x\in\left[\frac{\theta}{2}, u_1 \right]$. Thus $\Im\Psi\left(\frac{\theta}{2},y\right)<0,\Im\Psi\left(u_1, y\right)>0$ for all $y>0$. Now we arbitrarily fix some $\widetilde{y}>0$ and find a $\widetilde{x}\in\left(\frac{\theta}{2}, u_1 \right)$ with $\Im\Psi\left(\widetilde{x},\widetilde{y}\right)=0$.
    
    We claim: as long as $\Im\Psi(x_3,y_3)=0$ for some $(x_3,y_3)\in(\theta/2, u_1)\times(0,\infty)$, we have $\frac{\partial\Im\Psi}{\partial x}(x_3,y_3)>0$. Actually, if we conversely assume $\frac{\partial\Im\Psi}{\partial x}(x_3,y_3)\leq0$, then $\frac{\partial\Im\Psi}{\partial x}(x,y_3)<\frac{\partial\Im\Psi}{\partial x}(x_3,y_3)\leq0$ for all $x\in(x_3, u_1)$, and thus $\Im\Psi(u_1, y_3)<\Im\Psi(x_3,y_3)=0$ is absurd.
    
    Therefore $\frac{\partial\Im\Psi}{\partial x}(\widetilde{x},\widetilde{y})\leq0$. We consider a dynamical system $(x(t),y(t))$ defined by
\begin{equation}\label{dynamical_system_through_tildexy}
    \begin{cases}
        x'=-\dfrac{\partial\Im\Psi(x,y)/\partial y}{\partial\Im\Psi(x,y)/\partial x},\\
        y'=1,
    \end{cases}\quad\text{and} \quad(x(0),y(0))=(\widetilde{x},\widetilde{y}).
\end{equation}
Suppose the maximal time interval is $t\in(\alpha_0,\beta_0)$. Then we have $\Im\Psi(x(t),y(t))=0$ and $y(t)=t+\widetilde{y}$ for all $t\in(\alpha_0,\beta_0)$. Moreover, $\frac{\partial\Im\Psi}{\partial x}(x(t),y(t))<0$ and $x(t)\in(\theta/2,x_1)$ for all $y(t)>0$. This implies that $\beta_0=\infty$ and $\alpha_0\leq -\widetilde{y}$. However, $y(t)$ cannot attain $0$ because $\frac{\partial\Im\Psi}{\partial x}(x,0)=0$. Hence $\alpha_0=-\widetilde{y}$.

When $t\to \infty$, we have $x\to\left(\frac{\theta}{2}\right)^+$ in order to keep $\Im\Psi(x,y)=0$. Assume there exists $t_n\to (-\widetilde{y})^+$ such that $x(t_n)\to x_4\in[\theta/2, u_1)$. Since $\frac{\partial\Im\Psi}{\partial y}(x,0)=f(x)\leq f(x_4)<0$ for all $x\in[\theta/2,x_4]$, where $f(x)=\frac{4x-2\theta}{\sigma^2}-\tan(x)$, for sufficiently small $\varepsilon_1,\varepsilon_2>0$ we have $\frac{\partial\Im\Psi}{\partial y}(x,y)<0$ for $(x,y)\in[\theta/2,x_4+\varepsilon_1]\times[0,\varepsilon_2]$. Then for large $n$, $(x(t_n),y(t_n))\in[\theta/2,x_4+\varepsilon_1]\times[0,\varepsilon_2]$ and hence $\Im\Psi(x(t_n),y(t_n))<0$, contradicting the fact $\Im\Psi(x(t_n),y(t_n))=0$. Consequently, we obtain $x(t)\to u_1$ as $t\to (-\widetilde{y})^+$.

In conclusion, the contour $(x(t),y(t))$ given by the dynamical system \eqref{dynamical_system_through_tildexy} can be seen as starting at $(u_1,0)$ and ending at $(\theta/2,\infty)$, which is  denoted by $\Sigma_1$.
\end{proof}

\subsection*{Acknowledgements}

Dong Wang was partially supported by the National Natural Science Foundation of China under grant number 12271502, and the University of Chinese Academy of Sciences start-up grant 118900M043. We thank Jianping Jiang for helpful discussions.



\renewcommand\refname{References}

\end{document}